\documentclass{article}

\usepackage{microtype}
\usepackage{graphicx}
\usepackage{subfigure}
\usepackage{booktabs}
\usepackage{array}
\usepackage{xcolor}
\usepackage{pgfplots}
\usepgfplotslibrary{groupplots}
\pgfplotsset{compat=1.17}
\usetikzlibrary{positioning,arrows.meta,fit,patterns,decorations.pathreplacing,backgrounds}

\usepackage{xspace}
\usepackage{pifont}
\newcommand{\tinyskip}{\par\addvspace{2pt}}
\newcommand{\sys}{UltraSim\xspace}
\newcommand{\mypar}[1]{\tinyskip\noindent\textbf{#1.}\xspace}
\newcommand{\yes}{\ding{51}}
\newcommand{\no}{\ding{55}}

\usepackage{hyperref}

\usepackage[accepted]{mlsys2025}
\usepackage{etoolbox}
\hypersetup{pdfsubject={}}
\makeatletter
\patchcmd{\@makecaption}{\vskip 10pt}{\vskip 3pt}{}{}
\AtBeginDocument{\pretocmd{\caption}{\ifhmode\par\fi}{}{}}
\makeatother

\mlsystitlerunning{\sys: Packet-Level Simulation of AI Clusters at GPU Speed}

\begin{document}

\twocolumn[
\mlsystitle{\sys: Simulating Large-Scale AI Clusters \\ at Packet Level on GPUs}

\begin{mlsysauthorlist}
\mlsysauthor{Man-Kit Sit}{uoe}
\mlsysauthor{Matej Sandor}{uoe}
\mlsysauthor{Yi-Chieh Wang}{uoe}
\mlsysauthor{Guangming Sheng}{tencent}
\mlsysauthor{Nick Lau}{tencent}
\mlsysauthor{Luo Mai}{uoe}
\par\vspace{2pt}
\textsuperscript{1}University of Edinburgh \quad \textsuperscript{2}Tencent
\end{mlsysauthorlist}

\mlsyskeywords{Network Simulation, Distributed Training, GPU}

\vskip 0.3in

\begin{abstract}
Deploying LLM workloads efficiently on a large cluster requires
exploring many configurations of parallelisation, placement, and
communication, which is impractical on a production cluster.
Packet-level simulation provides the fidelity this exploration needs,
but CPU-based simulators need hours per training step across thousands
of GPUs, so a design sweep takes weeks. GPU simulators trade off causality or the lossless
transport of AI clusters for speed.
We present \sys, a packet-level simulator for AI clusters that runs
entirely on a GPU as a single persistent kernel. Our key observation is
that the flows of an LLM workload and their order are known before the
simulation, and only their timing depends on the network. This separation
lets \sys process the packets of thousands of flows in parallel while
preserving causality and lossless transport.
On one physical GPU, \sys simulates a 2,048-GPU training step of
DeepSeek V4-Pro in 3 hours, which SimAI does not finish in two
days. It simulates LLM training and inference up to 109$\times$ and
138$\times$ faster than SimAI, and a synchronous reinforcement learning
step on eight GPUs within 4.7\% of the real deployment. On a single
4,096-GPU all-to-all it is 82$\times$ faster than ns-3,
with round-trip and flow completion times within 0.1\%. \sys
reduces AI cluster configuration exploration from weeks to
hours.
\end{abstract}
]

{\let\thefootnote\relax\footnotetext{\hspace*{-\footnotesep}Correspondence to: Man-Kit Sit \textless{}mankit.sit@ed.ac.uk\textgreater{}.}}

\section{Introduction}
\label{sec:intro}

AI workloads increasingly span thousands of GPUs~\citep{llama3}, making network performance a first-order determinant of training and inference time. Workloads interleave computation with collective communication, whose completion times depend on network contention, congestion control, and flow control. In a production LLM cluster, for example, inter-pod congestion increased all-to-all communication time by up to 37\%~\citep{meng2025astral}. Deployment decisions, including parallelism strategy, network configuration, and system optimisations, therefore require careful evaluation. However, a single experiment on a physical cluster can consume thousands of GPU-hours.

Packet-level simulation offers a way to evaluate the configurations without deploying them on the physical cluster. Unlike flow-level and analytical models, it captures the interactions among packet transmission, queueing, congestion control, and flow-control pauses that dominate performance under congestion. Flow-level and analytical models can misestimate training-iteration time by more than 120\%~\citep{shen2025atlahs}. In our measurements, an analytical model misestimates the completion time of a 2,048-GPU all-to-all collective by 43\%. CPU-based packet-level simulators, including ns-3~\citep{ns3} and SimAI~\citep{wang25simai}, an extension of ns-3 for LLM workloads, provide the required fidelity but are too slow for extensive design-space exploration. GPU-based simulators~\citep{gedes,gui25multiverse,nsx} relax causality, leave the lossless transport unspecified, or evaluate only on synthetic traffic.

\begin{figure}[t]
\centering
\includegraphics[width=\columnwidth]{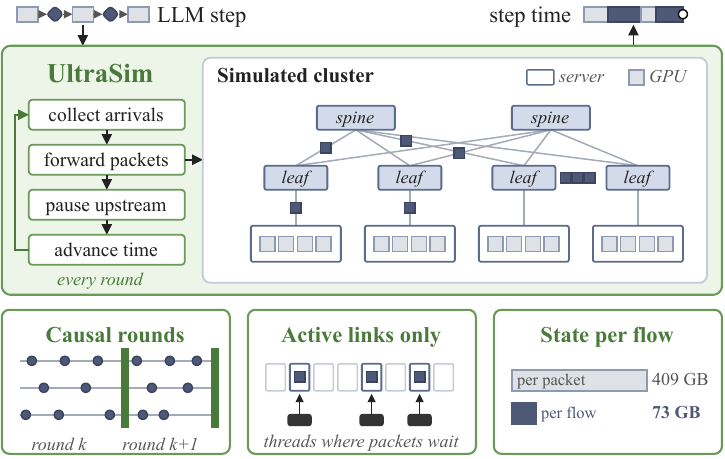}
\caption{\textbf{\sys overview.} An LLM workload is simulated in rounds. Rounds preserve causality, GPU threads serve only active links, and the kernel keeps only per-flow state.}
\label{fig:teaser}
\end{figure}

The simulation cost grows quickly with cluster scale. Scaling from 256 to 2,048 simulated GPUs (8$\times$) increases SimAI's runtime for one Qwen3-32B layer by 12.5$\times$. Simulating a 2,048-GPU all-to-all takes ns-3 21.0\,s with 32 threads and 35.3\,s with 128, as thread overhead outgrows the added parallelism. Even at the best thread count, SimAI needs 13 hours to simulate one Qwen3-32B 2,048-GPU training step and 1.7 hours for four 256-GPU decode steps. At this speed, evaluating ten candidate configurations takes nearly a week, which severely limits practical exploration.

GPUs offer substantial parallelism, but exploiting it for packet-level simulation presents three challenges. First, \emph{causality constrains execution}: packets need to be resolved in dependency order, limiting concurrent execution. Second, \emph{available parallelism is sparse and dynamic}: links with pending packets are distributed across the network, and the active set changes rapidly as simulated time advances. Third, \emph{GPU memory capacity is limited} relative to the state required to simulate billions of packet events over the training step. Existing GPU-based simulators fall short on each challenge. First, GeDES~\citep{gedes} and Multiverse~\citep{gui25multiverse} relax causality. Second, GeDES checks every flow in every time slot, although in 88\% to 97\% of the slots no flow has a packet to forward. Third, GeDES allocates about 12\,KB for every flow and runs out of GPU memory on a 4,096-GPU all-to-all.

Our key observation is that these compromises are unnecessary for LLM workloads, whose collective communication can be fully captured before the simulation. Once a model step (training, prefill or decode) is captured, including MoE token routing and request scheduling, every flow is known: endpoints, size, and transmission order at each GPU. Network behaviour only determines when the flows start and complete. This separation between a known communication schedule and network-dependent timing enables the simulator to plan computation and memory in advance.

We present \sys, a GPU-based packet-level simulator for AI clusters that exploits the collective structure to achieve scalable simulation while preserving causality and lossless transport. \sys plans simulation work from the workload's communication schedule and resolves packet timing at runtime, enabling the simulation to execute within a single persistent GPU kernel. To preserve causality, \sys derives inter-flow dependencies and advances simulated time in rounds bounded by link latency, ensuring that no event executes before its dependencies are resolved. To exploit parallelism, \sys maintains a compact set of active links using the precomputed plan, assigning GPU threads only to links with pending work. To bound memory consumption, \sys preallocates per-flow and per-link state from the plan, so memory usage scales with the number of flows instead of the number of packet events. \sys also models lossless transport semantics, including PFC pauses that propagate backpressure across links.

In summary, this paper makes three contributions:

\mypar{(1) Exploiting collective structure for GPU packet-level simulation} We identify the predetermined communication schedule of AI workloads as the key to addressing the causality, parallelism, and memory constraints of GPU-based packet-level simulation. We show how the structure enables simulation planning while preserving packet-level causality and lossless transport semantics.

\mypar{(2) A persistent GPU simulation kernel} We design and implement a persistent GPU kernel that simulates an entire model step in a single invocation, combining work planning with runtime resolution of packet timing.

\mypar{(3) An end-to-end pipeline from framework to simulated time} We integrate framework tracing, trace-to-flow lowering, and packet-level simulation into a unified pipeline illustrated in Figure~\ref{fig:teaser}. Tracing runs on the host CPU, and the simulation requires only a single physical GPU.

We evaluate \sys on LLM training, inference and reinforcement learning. On a single physical GPU, \sys simulates a 2,048-GPU Qwen3-32B training step in 7.2 minutes against SimAI's 13 hours on 32 CPU threads
(109$\times$), and a training step of DeepSeek V4-Pro, a
1.6-trillion-parameter model, in 3 hours, which SimAI
does not finish in two days. For inference, it simulates four 256-GPU Qwen3-235B-A22B decode
steps in 44\,s against 1.7 hours (138$\times$), and every serving metric of a disaggregated vLLM deployment
falls within 8\% of the real deployment. For reinforcement learning,
it predicts a synchronous eight-GPU post-training step within 4.7\% of the real deployment. On a single 4,096-GPU all-to-all, \sys is 82$\times$ faster than ns-3, with round-trip and flow completion times within 0.1\%.
\section{Background}
\label{sec:background}

\begin{figure*}[t]
\centering
\pgfplotsset{
  chal/.style={
    scale only axis,
    width=0.235\textwidth,
    height=1.5cm,
    tick label style={font=\footnotesize},
    label style={font=\footnotesize},
    xlabel shift=-3pt,
    ylabel shift=-3pt,
    legend style={font=\footnotesize, draw=none, fill=none, inner sep=1pt},
    legend cell align=left,
  }
}
\subfigure[More threads make ns-3 slower.]{%
\begin{tikzpicture}
\begin{axis}[chal, ybar, bar width=10pt, ymode=log, log origin=infty,
  ymin=5, ymax=1000, ylabel={time (s)},
  symbolic x coords={all-to-all, ring all-reduce}, xtick=data,
  xtick style={draw=none}, enlarge x limits=0.35,
  legend style={at={(0.5,1.0)}, anchor=south, legend columns=3,
    /tikz/every even column/.append style={column sep=4pt}},
  legend image code/.code={\draw[#1] (0cm,-0.1cm) rectangle (0.25cm,0.1cm);}]
\addplot+[fill=black!20, draw=black!60] coordinates {(all-to-all,21.0) (ring all-reduce,316)}; \addlegendentry{32 threads}
\addplot+[fill=black!45, draw=black!60] coordinates {(all-to-all,30.3) (ring all-reduce,379)}; \addlegendentry{64}
\addplot+[fill=black!75, draw=black!60] coordinates {(all-to-all,35.3) (ring all-reduce,449)}; \addlegendentry{128}
\end{axis}
\end{tikzpicture}}
\hfill
\subfigure[CDF of the share of flows active.]{%
\begin{tikzpicture}
\begin{axis}[chal, xmode=log, xmin=0.001, xmax=100, ymin=0, ymax=1.02,
  log ticks with fixed point, xtick={0.001,0.01,0.1,1,10,100},
  xticklabels={0,0.01,0.1,1,10,100}, ytick={0,0.5,1},
  xlabel={flows active (\% of all)},
  ylabel={share of\\layer's time}, ylabel style={align=center},
  legend style={at={(0.5,1.0)}, anchor=south, legend columns=2,
    /tikz/every even column/.append style={column sep=6pt}},
  clip=true]
\addplot+[no marks, thick, blue!70!black] table[x=pct, y=cdf] {data/active_cdf_c14.dat};
\addlegendentry{dense layer}
\addplot+[no marks, thick, red!70!black] table[x=pct, y=cdf] {data/active_cdf_c26.dat};
\addlegendentry{MoE layer}
\end{axis}
\end{tikzpicture}}
\hfill
\subfigure[Qwen3-30B-A3B training step.]{%
\begin{tikzpicture}
\begin{axis}[chal, xmode=log, ymode=log, log basis x=2,
  xmin=180, xmax=5200, xtick={256,1024,2048},
  xticklabels={256,{1,024},{2,048}},
  ymin=1e6, ymax=1e11, ytick={1e6,1e8,1e10},
  yticklabels={$10^6$,$10^8$,$10^{10}$},
  xlabel={simulated GPUs}, ylabel={count}, clip=false]
\addplot+[mark=*, thick, black, mark options={fill=black}]
  coordinates {(256,2254073856) (1024,6392119296) (2048,12784238592)}
  node[right, font=\footnotesize, black] {packets};
\addplot+[mark=square*, thick, red!70!black, mark options={fill=red!70!black}]
  coordinates {(256,6765056) (1024,24969216) (2048,49938432)}
  node[right, font=\footnotesize, black] {flows};
\end{axis}
\end{tikzpicture}}
\vspace{-2mm}
\caption{Challenges of packet-level simulation at cluster scale, measured
on up to 2,048 simulated GPUs.}
\label{fig:challenges}
\end{figure*}
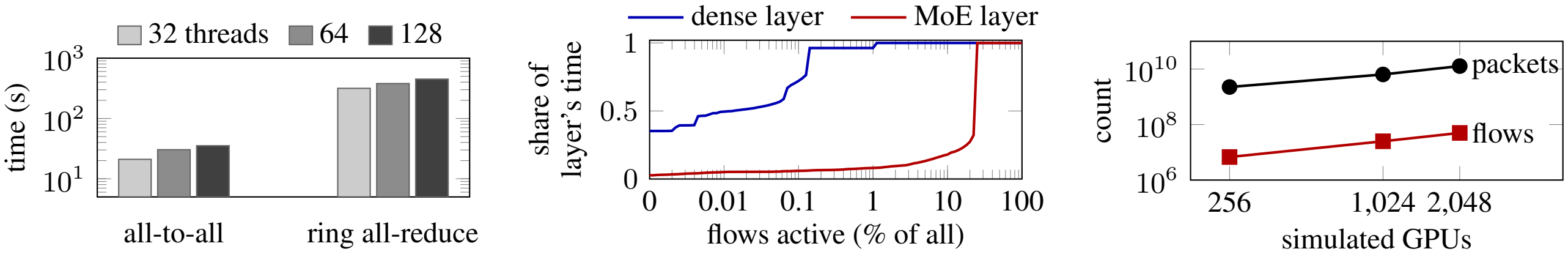

\subsection{Collective communication in LLM workloads}
\label{sec:background:collectives}

Because of their scale, LLM workloads are distributed across many GPUs. In 
frameworks such as Megatron-LM~\citep{shoeybi19megatron}, the GPUs
exchange intermediate results through \emph{collective operations}.
Data and tensor parallelism synchronise through an \emph{all-reduce}, which
sums a tensor across a group of GPUs. Expert parallelism distributes the
experts of a Mixture-of-Experts (MoE) model across GPUs and routes tokens
with two \emph{all-to-alls} per layer, in which every GPU passes a distinct
part of its data to every other GPU of its group. An all-to-all issues all
transfers at once. An all-reduce typically proceeds as a \emph{ring}, in
which each GPU forwards a chunk to its successor in every \emph{ring step}
and begins the next ring step only after receiving a chunk from its
predecessor. A collective completes when its last transfer does, so a
delay in the network directly extends the training step or, in inference,
the latency of each token.

\subsection{Packet-level network simulation}
\label{sec:background:simulation}

Within a server, GPUs communicate through an NVLink switch. Across
servers, each GPU has a dedicated \emph{NIC}. NICs are
interconnected by a network of switches. A transfer between two GPUs forms
a \emph{flow}, which the source NIC divides into \emph{packets}.
A packet-level simulator determines when each packet reaches each hop of
its route. A link transmits one packet at a time. The packet
reaches the next hop after its transmission time and the link's
propagation delay. Each arrival and departure is an \emph{event}, and
causality requires that every event be processed after all events that
can affect it. Conventional simulators enforce the order through a
single event queue and are therefore sequential. Conservative parallel
simulators~\citep{chandy79,fujimoto90} partition the network and exploit
the fact that a packet requires at least one link delay, the
\emph{lookahead}, to reach another partition. Each partition advances
independently by one lookahead, after which all partitions exchange
packets and synchronise.

\subsection{Lossless RDMA transport}
\label{sec:background:rdma}

AI clusters transfer data with RDMA over Converged Ethernet
(RoCE)~\citep{khan2022roce}, which requires a lossless network.
Production LLM clusters~\citep{peng2025barre,meng2025astral} commonly
keep the network lossless with Priority Flow Control (PFC), which pauses
a link when the buffer at its receiving end exceeds a threshold. They
pair it with a congestion control such as Data Center Quantized
Congestion Notification (DCQCN)~\citep{zhu15dcqcn}, which reduces a
flow's rate when queues along its route build up. Both delay
packets: in one cluster, cascading pauses known as a \emph{PFC storm}
halved training efficiency~\citep{meng2025astral}. A simulator that
predicts the performance of LLM workloads must capture these delays.
\section{Motivation}
\label{sec:motivation}

\subsection{Limitations of existing simulators}
\label{sec:motivation:scale}

\mypar{CPU simulators are accurate but too slow at cluster scale}
SimAI~\citep{wang25simai} simulates LLM workloads at packet level with a
multithreaded ns-3 derived from Unison~\citep{bai24unison}, and reaches
98.1\% alignment with production clusters~\citep{wang25simai}. One 2,048-GPU
training step, however, takes 21.3 hours for GPT-OSS 120B
and more than 42 hours for Llama~3 405B. More threads do not close the gap.
Its ns-3 parallelises over whole switches and NICs, and a 2,048-GPU
all-to-all takes 21.0\,s with 32 threads but 35.3\,s with 128
(Figure~\ref{fig:challenges}(a)).

\mypar{Approximation sacrifices fidelity under congestion}
Reducing the cost of packet-level simulation through approximation sacrifices fidelity. 
Extrapolating from a single layer neglects the overlap of communication across layers, since the all-reduces of
neighbouring layers are concurrent in the backward pass. For Llama~3
405B, scaling the simulated time of one layer by the number of layers
overestimates the training step time by 41\% (6.13\,s vs.\ 4.34\,s). Approximate
simulators~\citep{parsimon,mimicnet,m3,long2026wormhole,wang2026hygra}
replace parts of the network with coarser or learned models, or skip
repetitive periods. These approximations are weakest under
congestion, which determines the outcome of deployment decisions.

\mypar{GPU simulators give up causality, lossless transport, or realistic workloads}
GeDES~\citep{gedes} orders the events of a time slot by their dependencies
and not their timestamps, and it simulates TCP instead of the lossless
RDMA transport of LLM clusters. Multiverse~\citep{gui25multiverse} simulates
DCQCN on model workloads, but advances in constant increments of the smallest
link delay and accepts the resulting timing error. The parallelism comes
from batching independent experiments. NSX~\citep{nsx} preserves causality and spreads one simulation across
several GPUs, but its evaluation uses only synthetic bisection traffic, and
it does not state the transport it simulates. Table~\ref{tab:systems}
summarises these systems beside the CPU and approximate simulators. No existing system
combines GPU execution, causality, full packet-level detail and lossless
RDMA.

\subsection{Challenges of GPU packet-level simulation}
\label{sec:motivation:challenges}

\begin{table}[t]
\centering
\small
\begin{tabular*}{\columnwidth}{@{\extracolsep{\fill}}lcccc@{}}
\toprule
System & HW & Causality & \shortstack{Full\\packet level} & \shortstack{Lossless\\RDMA} \\
\midrule
SimAI      & CPU & \yes & \yes & \yes \\
Wormhole   & CPU & \yes & \no & partial \\
HyGra      & CPU & \yes & \no & n/s \\
GeDES      & GPU & \no & \yes & \no \\
NSX        & GPU & \yes & \yes & n/s \\
Multiverse & GPU & \no & \yes & partial \\
\midrule
\textbf{\sys} & GPU & \yes & \yes & \yes \\
\bottomrule
\end{tabular*}
\caption{\textbf{Packet-level simulators for AI clusters.} Causality:
packets are processed in dependency order. Full packet level: no period
is skipped or approximated. Lossless RDMA: RDMA over a network that
pauses rather than drops packets; partial: RDMA congestion control only.
n/s: not stated.}
\label{tab:systems}
\end{table}

A GPU offers thousands of threads, but packet-level simulation is
not naturally suited to them. Porting an event-driven simulator to the GPU directly runs into
three problems: causality serialises the simulation, most threads have no
work, and the state does not fit in memory. We quantify each on 2,048
simulated GPUs in Figure~\ref{fig:challenges}.

\mypar{C1. Preserving causality without serialising the simulation}
A packet's arrival at a link depends on every packet forwarded before it,
and the dependency chains are long. One ring all-reduce across the 256
data-parallel GPUs of a Llama~3 405B training step chains 510 ring steps and more
than 260,000 dependent packet transmissions. Each training step issues 378 such
collectives. The simulator must therefore find work that is independent
over a span of simulated time, execute it in parallel, and synchronise only
at the end of each span, while preserving causality.

\mypar{C2. Finding sparse, shifting work every round}
Within a span, the work is sparse and keeps moving. On a dense
2,048-GPU Qwen3-32B layer, about 2,900 of the network's
14,000 links have work in a round, and fewer than 1\% of flows are active
for 96\% of the layer's time (median 0.013\%,
Figure~\ref{fig:challenges}(b)). The simulator must locate this work in
every round across tens of thousands of threads, and locating it must cost
less than performing it.

\mypar{C3. Fitting billions of packets into GPU memory}
For a single 2,048-GPU training step of Qwen3-30B-A3B, a record 
for every packet means 12.8 billion records. At 32 bytes per record, the packet state requires 409\,GB, 
which exceeds the memory of any current GPU. The simulator must therefore
reduce the memory required to represent network state
without sacrificing packet-level fidelity.

\section{\sys}
\label{sec:design}

\subsection{Overview}
\label{sec:design:overview}
\label{sec:design:model}

\begin{figure}[t]
\centering
\includegraphics[width=\columnwidth]{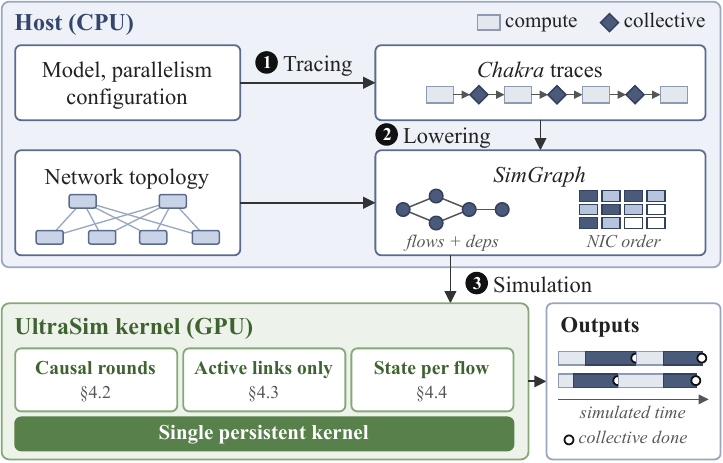}
\caption{\textbf{The core stages of \sys}. Tracing captures the framework's workload on the host; 
lowering turns the traces into a SimGraph of flows, their dependencies
and each NIC's transfer order; the persistent \sys kernel simulates the
SimGraph.}
\label{fig:overview}
\end{figure}

We present \sys, a GPU-based packet-level simulator.
\sys{} takes a framework program and a description of the network topology, 
and returns the simulated time of one model step, together with the release and completion
time of every flow and operation. As shown in Figure~\ref{fig:overview},
it proceeds in three stages: tracing and lowering run once on the host CPU,
followed by the simulation that runs as a single persistent kernel on the GPU.

\mypar{\textcircled{\scriptsize 1} Tracing} \sys{} traces the workload,
such as a Megatron-LM training iteration, on a host without GPUs and
records its computations and collectives as Chakra
traces~\citep{sridharan23chakra}. \sys never computes the model's outputs,
so data-dependent behaviour, such as expert routing and response lengths,
enters as an input, and the workload's communication is known before its
simulation.

\mypar{\textcircled{\scriptsize 2} Lowering} Lowering converts the traces
into a \emph{SimGraph}, the input to the kernel. Figure~\ref{fig:simgraph}
shows the SimGraph of a ring all-reduce. Its \emph{operation graph} links
the computations, each with a duration from a user-chosen compute cost
model, to the communication they wait on. Its \emph{flow table} breaks
every collective into point-to-point flows, each recording source,
destination, number of packets, and what releases it: an operation, or
the arrival of an earlier flow. Lowering also derives each NIC's
transfer order.

\mypar{\textcircled{\scriptsize 3} Simulation} The \sys{} kernel simulates
the SimGraph on a two-tier, rail-optimised leaf-spine
network~\citep{nvidiaspectrumx} with static link delays and routes, and
bounded switch buffers, modelling congestion control with DCQCN and flow
control with PFC. The host launches the kernel once, and the entire workload
is simulated on the GPU: when a flow's last packet arrives, the operation waiting
on it is notified, and each completed operation releases the operations
and flows that follow. The completion time of the last operation is the
simulated time of the workload.

\mypar{Inference and RL rollout} For inference and the rollout of reinforcement learning (RL), \sys runs vLLM's
own scheduler in a closed loop. The scheduler forms each batch, \sys
simulates it, and its simulated time advances the scheduler's clock.

The kernel addresses causality, parallelism and memory
(\S\ref{sec:motivation:challenges}) based on the following insights:

\begin{figure}[t]
\centering
\includegraphics[width=\columnwidth]{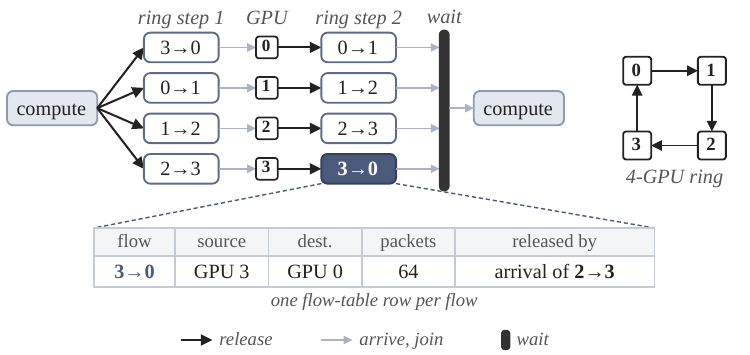}
\caption{\textbf{SimGraph example.} Four-GPU ring all-reduce in two ring
steps. The arrival of a flow of the first ring step releases each flow of
the second. The flow table holds one row per flow.}
\label{fig:simgraph}
\end{figure}

\mypar{Insight 1: Link delays create windows of independent work}
A packet forwarded on a link reaches the other end only after the link's delay, so within a short
window of simulated time no link can affect another. All links can
therefore be simulated in parallel within a window. \sys{} advances
the network in \emph{causal rounds} sized to this window and synchronises
only between them (\S\ref{sec:design:waves}).

\mypar{Insight 2: Collectives determine each NIC's transfer order} The collectives determine
each NIC's transfer order before the simulation starts: a ring all-reduce
passes its chunks in a static sequence, and an all-to-all releases its flows
together. The active flows are therefore part of each NIC's schedule. 
Each round, \sys{} serves \emph{active links only}: it assigns warps to NICs with recorded work and, within
each NIC, visits only the active flows in its schedule. The cost of a
round thus follows the work (\S\ref{sec:design:planning}).

\mypar{Insight 3: Memory scales with flows and buffers}
Packets do not all exist at once. A packet needs its state only while it is on a link or in a
switch buffer. That is bounded by link capacity and buffer sizes. Everything else
that describes a packet, including its route, rate, and progress,
is shared by all packets of its flow. \sys{} therefore keeps \emph{state
per flow}: shared state is stored once per flow, and in-flight packets are
32-byte records in pools sized from the simulated hardware. Memory then
grows with the number of flows and the size of the network. 
The same training step then fits in 73\,GB instead of 409\,GB (\S\ref{sec:design:state}).

When one physical GPU is insufficient for the simulation due to memory or concurrency constraints, \sys{} partitions the simulated
network across several physical GPUs (\S\ref{sec:design:multigpu}).

\subsection{Synchronous Link-Parallel Execution Model}
\label{sec:design:waves}

A packet-level simulation must process every event in dependency order. 
Doing so one event at a time leaves a GPU idle, and letting threads advance 
independently risks processing events out of order. The execution model uses a simple
observation: a packet forwarded on a link cannot reach the next link
before that link's delay has elapsed. Within a short enough span of
simulated time, no link can influence another, and all links
can be simulated in parallel.

\begin{figure}[t]
\centering
\includegraphics[width=\columnwidth]{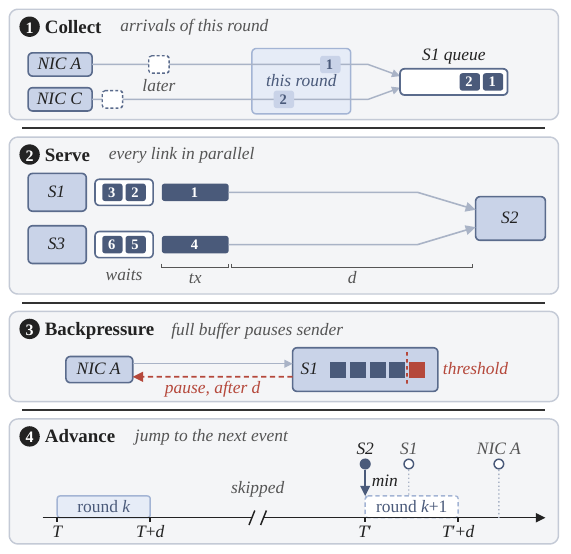}
\caption{\textbf{Round execution model.} Grid-wide synchronisation between phases. 
A round ends before any packet forwarded in it can arrive, and the kernel skips idle stretches of simulated time.}
\label{fig:round}
\end{figure}

\mypar{Rounds} Figure~\ref{fig:round} shows how \sys{} applies this
observation. We divide simulated time into \emph{rounds}, each a span that all links process together. 
A round begins at the earliest time at which any link, at a switch or a NIC, has work to
do. It ends at the earliest time at which a packet forwarded during the
round could arrive at another link. No packet forwarded in a round can
arrive within it, so each link's work in the round depends only on packets
from earlier rounds, and every link can proceed without waiting. The kernel skips the stretches of simulated time in which all links are idle.

\mypar{Phases} Figure~\ref{fig:round} expands one round,
\emph{round~$k$}, into its four phases. The dark bars between them are
grid-wide synchronisations, the only points at which threads wait for one
another.

\emph{(1) Collect.} Every link takes the packets that arrive during the round from its incoming links. 
From this point, the link holds all the input it needs for the round.

\emph{(2) Serve.} Every link forwards its waiting packets independently.
Following the store-and-forward rule, a packet departs once it has fully
arrived and the link has finished transmitting the previous packet, and it
reaches the next link one transmission time plus one link delay later. A
NIC's link additionally receives packets addressed to it, returns
acknowledgements, updates its flows' rates according to DCQCN, and
selects the flow it forwards next.

\emph{(3) Backpressure.} PFC prevents buffer overflow by pausing the
sender of a link whose switch buffer fills past a threshold, and resuming
it once the buffer drains. Because a buffer can receive packets from
several links served by different threads, occupancy is known only
after every link has been served, which is why this phase follows
synchronisation. Each switch checks its buffers
and emits pause or resume signals upstream. As with a real pause frame, a
signal takes a link delay to arrive, so it takes effect in a later round.

\emph{(4) Advance.} Every link reports the earliest time it next has work
and the earliest time a packet it forwards could reach another link. The
minimum of these reports sets the start and end of round~$k{+}1$, closing the
loop shown in the figure.

The model follows conservative synchronous simulation~\citep{nicol93yawns,bai24unison} 
with three adjustments to suit a GPU. First, every piece of state has a
single writer, so the phases require no locks and the results are
identical for any number of threads. Second, a round lasts until the
earliest possible arrival rather than a constant lookahead of one link delay, which reduces the number of rounds.
Third, NIC pacing and congestion-control timers require no shared event
queue: each NIC keeps the due times of its own timers, applies those that
belong to the current round, and includes the
next one in its report during the Advance phase.

\subsection{Dynamic load assignment}
\label{sec:design:planning}

\begin{figure}[t]
\centering
\includegraphics[width=\columnwidth]{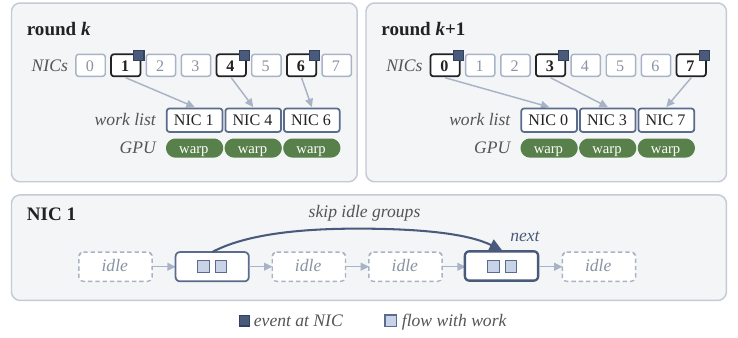}
\caption{\textbf{Dynamic load assignment.} Across the network, each NIC with work in
the round gets a warp, and each switch link gets a thread that returns
immediately if the link is empty. Within a NIC, the round visits only the
active flow groups of its circular schedule, starting after the last group
served.}
\label{fig:assignment}
\end{figure}

Rounds make links independent, but a round ends only when its slowest warp
finishes. The kernel must therefore assign threads only where there is work
and keep each warp's share small. Work is sparse at two levels: across the
network, only a scattered subset of links has packets in a given round, and
within a NIC, only a changing subset of its flows is active. The kernel
assigns work dynamically at both levels (Figure~\ref{fig:assignment}).

\mypar{Across the network} Switch and NIC links differ in cost. A switch link
only forwards packets, so it gets a single thread, which returns immediately
if the link is empty. A NIC link must also run the scheduling logic of its
flows, a chain of dependent operations, so it gets a full warp. In the
Collect phase, the kernel lists the NICs with work in the round: those with a
packet arriving, a timer expiring, or a flow being released. In the Serve
phase, it spreads this work over the whole grid, with one warp per listed NIC
and one warp per batch of switch links. When there is more work than warps,
each warp serves several items in sequence, and the round lasts as long as
the longest sequence.

\mypar{Within a NIC} Lowering gives each NIC a
\emph{schedule}: a circular list of \emph{flow groups}, each a set of flows
released together and served in FIFO order. In a ring all-reduce, the flows
of one ring step form a group, released when the previous ring step completes. In
an all-to-all, the flows form groups that rotate through destinations, all
released when the collective starts. Since every group's release condition is
known before the simulation begins, a NIC visits only its \emph{active}
groups, those with at least one active flow. Each round, the NIC recomputes
the next forwarding time of any group whose state changed, then, starting
after the last group served, selects the nearest active group that is ready
to forward. The round outputs the packets the NIC forwarded and the time at
which it next has work.

By contrast, ns-3 parallelises over whole switches and NICs on tens of
threads. Each NIC scans its flows from the last one served until it
finds an active one. Our kernel parallelises over individual links and skips
inactive flows entirely. This matters because activity is sparse: for the
dense 2,048-GPU layer of Qwen3-32B, each NIC holds about 730 of
the layer's 1.5 million flows, yet the median number of active flows across
the entire network is only 194. A NIC's round therefore touches at most one
flow group.

\subsection{Flow-granular packet state}
\label{sec:design:state}

\begin{figure}[t]
\centering
\includegraphics[width=\columnwidth]{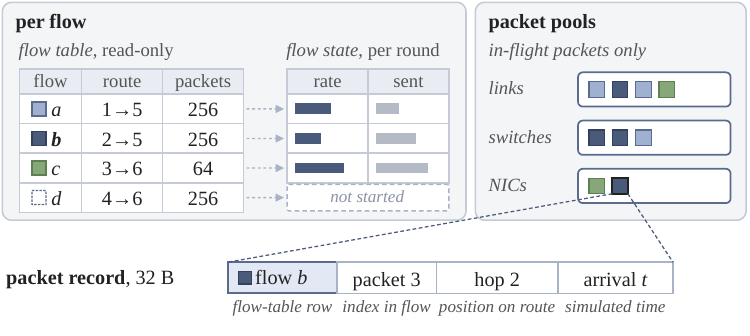}
\caption{\textbf{Flow-granular packet state.} Flow properties are stored
once per flow, in a read-only flow table and a constant-size flow state. Each
packet is a 32-byte record in one of three pools, sized by the simulated
links, switch buffers, and NICs.}
\label{fig:state}
\end{figure}

A single training step can involve billions of packets, too many to
store individually. The kernel bounds memory by keeping every piece of state
either once per flow or in a pool whose size is set by the simulated
hardware.

\mypar{Per-flow state} Most of a packet's state belongs to its flow: its
size, route, rate, and the acknowledgement it awaits. The kernel therefore
stores this state once per flow (Figure~\ref{fig:state}): what never changes
goes in a read-only \emph{flow table} built during lowering, and what changes
as the flow progresses goes in a \emph{flow state}. A packet
itself is only a 32-byte record naming its flow and its position in that
flow. The record is created when the packet is released and freed when it
lands.

\mypar{Bounded pools} Packet records live in three pools: packets in
flight on a link, packets queued in a switch, and packets acknowledged but
not yet counted at a NIC. Each pool is sized before the simulation starts
from what the simulated hardware can hold: a link's pool from its delay and
rate, a switch's from its buffer, and a NIC's from the bytes it may keep in
flight. Any remaining device memory then goes to the two largest pools, those
of links and NICs, so the simulation uses the full physical GPU.

As a result, memory scales with the number of flows and the size of hardware
buffers rather than the number of packets. A full 2,048-GPU training step of Qwen3-30B-A3B,
with 12.8 billion packets across 50 million flows, fits in 73\,GB on
one physical GPU, whereas a 32-byte record for every packet would need
409\,GB. If a pool fills, the simulation stops with an error naming the pool
rather than silently dropping a packet.

\subsection{Partitioning across physical GPUs}
\label{sec:design:multigpu}

One physical GPU bounds the size of the cluster \sys can simulate
and the time a round takes. Memory grows with flows, and a round lasts
longer when the busy links outnumber the warps of one grid. \sys
can therefore spread the simulation across several physical GPUs.

\mypar{Pod-level partitioning} The simulated network is partitioned by
pods, each a group of servers together with its leaf switches. \sys places each pod whole on one physical
GPU and spreads only the spine switches across the physical GPUs. The links
between leaf and spine switches are the only links whose two ends
lie on different physical GPUs. Every link and flow has one physical
GPU that holds its state, which the threads of the other GPUs read and
write directly through CUDA peer-to-peer access.

\mypar{Cross-GPU synchronisation} The Serve and Backpressure phases stay
within one physical GPU, since a link's work depends only on its incoming links.
The Collect phase ends with a synchronisation across GPUs. No GPU
therefore forwards a packet onto a cross-GPU link before every GPU has
taken this round's arrivals off its own. The Advance phase exchanges each
GPU's bound for the next round and takes the smallest. The kernel executes the same four phases on every GPU, 
with two synchronisations spanning the server.

The partition confines the frequent interactions to one physical GPU,
and only the packets between leaf and spine switches cross. The memory
of a simulation divides across the GPUs. The GPT-OSS 120B training step
under tensor parallelism 8 asks for 121.8\,GB, more than one physical GPU holds, and
is simulated on two physical GPUs, each holding 67.6\,GB of state with the packet
pools sized to the remaining memory.

\section{Implementation}
\label{sec:impl}

\sys is implemented in about 4.9k lines of CUDA for the kernel, about 9.0k lines of C++ for the lowering and about 28.9k lines of Python, of which 10.4k form the frontend. The frontend traces Megatron-LM, vLLM and verl in a fake CUDA environment built from PyTorch's fake tensors and process group, without executing them on a GPU. It records each workload as Chakra execution traces~\citep{sridharan23chakra}, with a duration from a compute cost model attached to each computation. The kernel is compiled just in time for each network configuration and number of physical GPUs and cached. Across physical GPUs it uses CUDA peer-to-peer access.

\section{Evaluation}
\label{sec:eval}

We evaluate \sys and answer four core questions:
(1)~How fast and how accurately does \sys simulate end-to-end workloads?
(2)~How closely does \sys match ns-3 at the packet level?
(3)~How much does each mechanism contribute to performance?
(4)~Which deployment questions can \sys answer that are impractical with existing simulators?

\subsection{Experimental setup}
\label{sec:eval:setup}

\mypar{Testbed and network} All simulators execute on servers with two
96-core AMD EPYC CPUs and eight NVIDIA H20 GPUs of 96\,GB; \sys and GeDES execute on
one physical GPU unless stated otherwise. The simulated cluster follows
NVIDIA's Spectrum-X reference architecture~\citep{nvidiaspectrumx}, servers
of eight GPUs on NVLink (3,600\,Gbps, 200\,ns) and a rail-optimised
leaf-spine network (400\,Gbps, 500\,ns links) with no oversubscription. The
single-collective experiments use fat trees with one GPU per server, the
only topology GeDES's public release can build.

\mypar{Models and workloads} We evaluate \sys on the following workloads:
\begin{itemize}
\item \textbf{Dense training:} Qwen3-32B and Llama~3 405B on 2,048 simulated GPUs
(TP 8, DP 256).
\item \textbf{MoE training:} Qwen3-30B-A3B, GPT-OSS 120B, Qwen3-235B-A22B
and DeepSeek V4-Pro (1.6T parameters) on 2,048 simulated GPUs (EP 128, DP 16).
\item \textbf{MoE inference:} Qwen3-235B-A22B serving a batch of 32
requests on 32 simulated GPUs (EP 32) and on 256 simulated GPUs (TP 2, EP 128), and
Qwen3-30B-A3B served by vLLM~\citep{kwon23vllm} with prefill-decode
disaggregation on eight GPUs.
\item \textbf{Dense inference:} Qwen3-32B decoding a batch of 32 requests
on 256 simulated GPUs (TP 8).
\item \textbf{Reinforcement learning (RL):} Qwen3-30B-A3B post-trained by
verl~\citep{sheng25hybridflow} with synchronous RL on eight GPUs.
\end{itemize}
TP, DP, and EP denote tensor, data, and expert parallelism. On every
workload SimAI also simulates, the two take identical traces, generated
once by SimAI's workload generator AICB and converted into Chakra traces.
\sys traces the vLLM and verl deployments from their own launch
configurations. For a fair comparison, MoE routing is uniform on both
sides, set through the routing options of Megatron-LM and vLLM, and a
skewed routing enters as an input.

\mypar{Baselines} On training and inference workloads we compare with
SimAI, and on single collectives with the ns-3 that SimAI uses for its
network, invoked directly, and with the GPU-based simulators
GeDES~\citep{gedes} and Multiverse~\citep{gui25multiverse}.
\sys runs on one physical GPU against SimAI and ns-3 on
32 CPU threads, their fastest setting (Figure~\ref{fig:challenges}(a)).
We patch them to finish at our scales, follow NCCL's collective transport and make
reproducible marking and pause decisions. \sys, SimAI and ns-3 simulate
the same transport, DCQCN over PFC, and GeDES implements TCP only.
Multiverse targets many independent experiments at
once; its public release takes 2,094\,s on a 128-GPU all-to-all where ns-3
takes 135\,ms and runs out of memory on 1,024 simulated GPUs, so we do not report it.

\mypar{Fidelity} We check the fidelity of \sys at three
levels. At the packet level, we compare with ns-3~\citep{ns3,bai24unison},
a full-fidelity packet-level simulator widely adopted in the networking
community. At the workload level, we compare with SimAI, a
state-of-the-art LLM workload simulator built on ns-3 and evaluated
against real clusters of up to 1,024 GPUs, where its iteration time of
dense LLM training is within 4\%~\citep{wang25simai}. At the deployment
level, we compare with real deployments on the testbed, which check the
entire pipeline, from tracing to simulation.

\mypar{Metrics} We report simulation time excluding setup on every side,
the event loop's wall-clock time for SimAI and ns-3 and the kernel's
execution time for \sys. For fidelity we report the mean relative error
of round-trip time over every packet and of flow completion time over every
flow against ns-3, with the absolute means on both sides. The reference is
sequential ns-3 wherever it finishes and ns-3 on 32 threads elsewhere.
Against a real deployment we report the relative error of each measured
time. \sys is \emph{deterministic}, and every result is identical across
thread configurations and physical GPUs.

\subsection{Simulation of LLM workloads}
\label{sec:eval:e2e}

\begin{table}[t]
\begin{center}
\begin{small}
\begin{tabular}{lrrr}
\toprule
Model & \sys & SimAI & Speedup $\uparrow$ \\
\midrule
Qwen3-32B & 7.2\,min & 13.0\,h & 109$\times$ \\
Qwen3-30B-A3B & 16.5\,min & 16.2\,h & 59$\times$ \\
GPT-OSS 120B & 21.2\,min & 21.3\,h & 60$\times$ \\
Llama 3 405B & 78.2\,min & $>$42\,h & $>$32$\times$ \\
DeepSeek V4-Pro & 182.5\,min & $>$48\,h & $>$15$\times$ \\
\bottomrule
\end{tabular}
\end{small}
\end{center}
\caption{Whole 2,048-GPU training steps, \sys on one
physical GPU against SimAI on 32 threads, whose simulated training step times agree
within 0.4\%.}
\label{tab:steps}
\end{table}

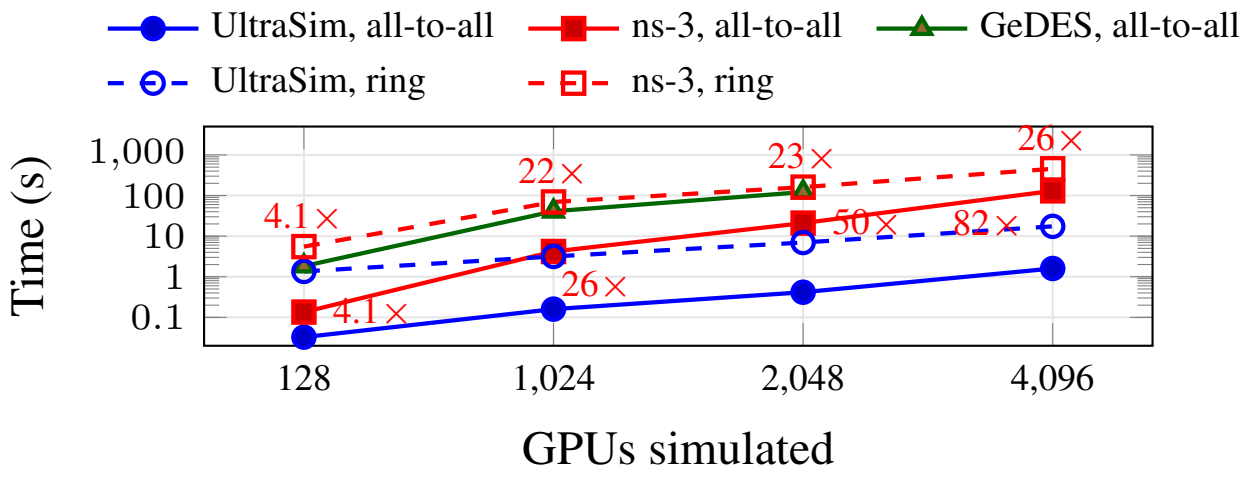
\begin{figure}[t]
\centering
\begin{tikzpicture}
\begin{axis}[
    scale only axis, width=0.76\columnwidth, height=1.45cm,
    ymode=log, ymin=0.02, ymax=5000, log ticks with fixed point, ytick={0.1,1,10,100,1000},
    xmin=0.6, xmax=4.4, xtick={1,2,3,4}, xticklabels={128,{1,024},{2,048},{4,096}},
    xticklabel style={font=\scriptsize}, yticklabel style={font=\scriptsize},
    xlabel={GPUs simulated}, ylabel={Time (s)}, label style={font=\small},
    legend style={font=\scriptsize, draw=none, at={(0.5,1.02)}, anchor=south, legend columns=3, /tikz/every even column/.append style={column sep=4pt}},
    legend cell align=left, grid=major, grid style={black!10},
]
\addplot+[mark=*, thick, blue] coordinates {(1,0.0326) (2,0.1595) (3,0.4161) (4,1.5987)};
\addlegendentry{\sys, all-to-all}
\addplot+[mark=square*, thick, red] coordinates {(1,0.135) (2,4.186) (3,20.967) (4,130.431)};
\addlegendentry{ns-3, all-to-all}
\addplot+[mark=triangle*, thick, black!60!green] coordinates {(1,1.833) (2,40.973) (3,121.829)};
\addlegendentry{GeDES, all-to-all}
\addplot+[mark=o, thick, dashed, blue, mark options={solid}] coordinates {(1,1.3543) (2,3.1621) (3,6.9683) (4,17.4242)};
\addlegendentry{\sys, ring}
\addplot+[mark=square, thick, dashed, red, mark options={solid}, nodes near coords, point meta=explicit symbolic, every node near coord/.style={font=\scriptsize, red, yshift=-1pt}] coordinates {(1,5.527)[4.1$\times$] (2,69.384)[22$\times$] (3,161.023)[23$\times$] (4,455.893)[26$\times$]};
\addlegendentry{ns-3, ring}
\node[font=\scriptsize, red, anchor=west, xshift=2pt] at (axis cs:1,0.135) {4.1$\times$};
\node[font=\scriptsize, red, anchor=north west, xshift=-2pt] at (axis cs:2,4.186) {26$\times$};
\node[font=\scriptsize, red, anchor=west, xshift=2pt] at (axis cs:3,20.967) {50$\times$};
\node[font=\scriptsize, red, anchor=north east, xshift=-2pt] at (axis cs:4,130.431) {82$\times$};
\end{axis}
\end{tikzpicture}
\caption{Time to simulate a single collective on a fat tree, \sys on one
physical GPU against ns-3 on 32 threads and, on the all-to-all, GeDES,
labelled with \sys's speedup over ns-3.}
\label{fig:collectives}
\end{figure}

\mypar{Single collectives} \sys outpaces ns-3 and GeDES on an all-to-all
and on a ring all-reduce (Figure~\ref{fig:collectives}), which are two representative collectives in LLM workloads. On an
all-to-all, whose flows are all active at once, the speedup over ns-3 grows
from 4.1$\times$ on 128 simulated GPUs to 82$\times$ on 4,096,
1.6\,s against 130\,s. On a ring all-reduce, whose flows wait on one another
ring step by ring step, it levels off at 22$\times$ to 26$\times$ from
1,024 simulated GPUs on. GeDES is slower than ns-3 on 32 threads by
5.8$\times$ to 14$\times$ and does not complete the all-to-all on
4,096 simulated GPUs.

\begin{figure*}[t]
\centering
\begin{tikzpicture}
\begin{axis}[
    scale only axis, width=0.9\textwidth, height=1.75cm,
    ybar, bar width=6pt, ymode=log, log origin=infty, ymin=1, ymax=400000,
    log ticks with fixed point,
    ylabel={Time (s)},
    xmin=0, xmax=20,
    xtick={1,2,3,5,6,7,9,10,11,13,14,15,17,18,19},
    xticklabels={256,{1,024\\Qwen3-32B},{2,048},256,{1,024\\Llama 3 405B},{2,048},256,{1,024\\Qwen3-30B-A3B},{2,048},256,{1,024\\GPT-OSS 120B},{2,048},256,{1,024\\Qwen3-235B-A22B},{2,048}},
    xticklabel style={align=center, font=\scriptsize},
    legend style={font=\scriptsize, draw=none, legend columns=2,
        /tikz/every even column/.append style={column sep=12pt},
        at={(0.5,0)}, anchor=north, yshift=-24pt},
    legend cell align=left, area legend,
    point meta=explicit symbolic,
    enlarge x limits=false,
]
\addplot+[fill=blue!60, draw=blue!80!black] coordinates {(1,2.4235) (2,3.1634) (3,6.2596) (5,15.4238) (6,18.9789) (7,32.776) (9,7.9399) (10,11.6353) (11,17.390) (13,5.7756) (14,8.5772) (15,12.7521) (17,15.8888) (18,22.3877) (19,34.5314)};
\addlegendentry{\sys{} (one physical GPU)}
\addplot+[fill=red!45, draw=red!70!black, nodes near coords, nodes near coords style={font=\scriptsize, black}] coordinates {(1,54.72)[23$\times$] (2,289.79)[92$\times$] (3,681.66)[109$\times$] (5,431.58)[28$\times$] (6,1616.45)[85$\times$] (7,3225.03)[98$\times$] (9,126.56)[16$\times$] (10,424.92)[37$\times$] (11,1265.66)[73$\times$] (13,98.81)[17$\times$] (14,317.71)[37$\times$] (15,919.08)[72$\times$] (17,259.79)[16$\times$] (18,789.70)[35$\times$] (19,2404.89)[70$\times$]};
\addlegendentry{SimAI (32 CPU threads)}
\end{axis}
\end{tikzpicture}
\caption{Time to simulate one training layer on 256, 1,024 and 2,048
simulated GPUs, \sys on one physical GPU against SimAI on 32 threads,
for two dense and three MoE models, labelled with \sys's speedup.}
\label{fig:training}
\end{figure*}
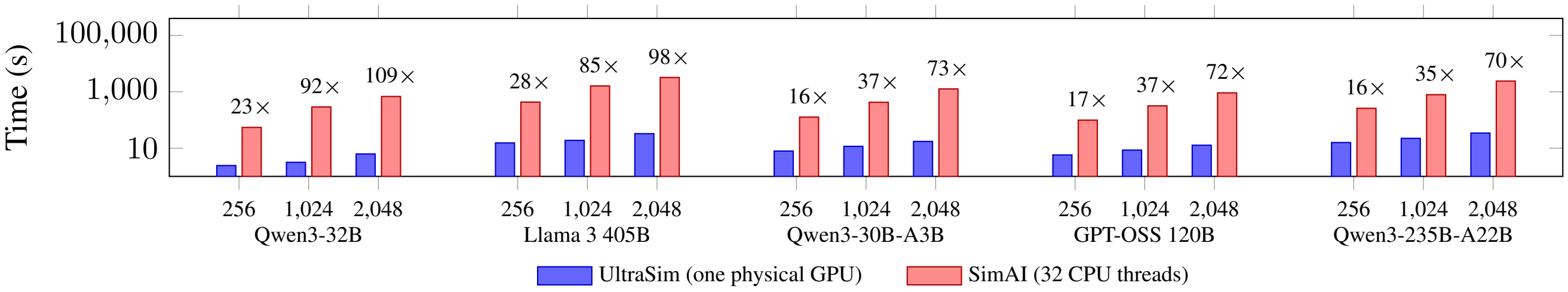

\mypar{Speedup across scales} \sys simulates one layer 16$\times$ to
109$\times$ faster than SimAI, and the speedup grows with the cluster
(Figure~\ref{fig:training}). From 256 to 2,048 simulated GPUs, SimAI's time
for Qwen3-32B grows 12.5$\times$ whereas \sys's grows 2.6$\times$. A
layer with fewer active flows gains more; on 2,048 simulated GPUs the
dense models gain 98$\times$ to 109$\times$ and the MoE models, whose
all-to-alls keep several flow groups active at once, 70$\times$ to
73$\times$.

\mypar{Training} \sys simulates a whole 2,048-GPU training
step in minutes where SimAI, the state-of-the-art packet-level
simulator for LLM workloads, takes hours, on the same workload and network
(Table~\ref{tab:steps}). Qwen3-32B takes 7.2 minutes on one
physical GPU against SimAI's 13.0 hours, 109$\times$ faster, and the
simulated training step times of the two agree within 0.4\%. Llama~3 405B
takes 78.2 minutes, and SimAI did not finish it within 42 hours.
DeepSeek V4-Pro, the largest model, takes 3.0 hours, and SimAI
did not finish it within 48 hours.

\begin{table}[t]
\begin{center}
\begin{scriptsize}
\setlength{\tabcolsep}{2pt}
\begin{tabular}{llrrrr}
\toprule
Model & Workload & GPUs & \sys & SimAI & Speedup $\uparrow$ \\
\midrule
Qwen3-235B-A22B & decode, 16 steps & 32 & 46\,s & 225\,s & 4.9$\times$ \\
Qwen3-235B-A22B & prefill & 32 & 65\,s & 241\,s & 3.7$\times$ \\
Qwen3-235B-A22B & decode, 4 steps & 256 & 44\,s & 6,129\,s & 138$\times$ \\
Qwen3-32B & decode, 16 steps & 256 & 52\,s & 4,179\,s & 81$\times$ \\
\bottomrule
\end{tabular}
\end{scriptsize}
\end{center}
\caption{LLM inference, \sys on one physical GPU
against SimAI on 32 threads.}
\label{tab:inference}
\end{table}

\mypar{Inference} \sys simulates LLM inference 3.7$\times$ to
138$\times$ faster than SimAI, while keeping simulated times within
0.4\% (Table~\ref{tab:inference}). Four 256-GPU decode steps of
Qwen3-235B-A22B take 44\,s against SimAI's 1.7
hours. The benefit is smallest where the network has little work, on 32
simulated GPUs where SimAI itself finishes in about four minutes, and on the
dense decode, whose tensor-parallel all-reduces stay on NVLink and leave
the network between servers idle 88\% of the time.

\mypar{Prefill-decode disaggregation} \sys simulates a disaggregated vLLM
deployment within 8\% of the real deployment on every serving metric.
Prefill-decode disaggregation~\citep{zhong24distserve,patel24splitwise,qin25mooncake}
prefills the prompt of a request on one pool of GPUs and decodes its
tokens on another, so the request's KV cache crosses the network between
the two. We serve a burst of 256 prompts with a prefill instance and a
decode instance of four GPUs each, and the KV transfer takes the rate
measured on the server. The time to the first token is 1.754\,s against
1.845\,s measured, and the time per output token 17.07\,ms against
18.55\,ms. The throughput and the time to serve the burst both fall
within 1.6\%.

\mypar{Reinforcement learning} \sys simulates a synchronous RL
post-training step within 4.7\% of the real deployment. In each RL step
vLLM generates responses and Megatron-LM~\citep{shoeybi19megatron}
updates the policy on the same eight GPUs, which then receive the new
weights. \sys builds the RL step from verl's launch configuration and
predicts 95.1\,s against 99.9\,s measured. The rollout and the weight
transfer fall within 0.2\%, and the policy update, 9.6\% shorter,
carries most of the gap.

\mypar{Scaling across physical GPUs} The partition across the physical
GPUs of one server extends what \sys can hold and shortens what it
already holds, with identical results. The largest all-to-all one
physical GPU holds spans 6,750 simulated GPUs; four hold 9,826. The 2,048-GPU
layer of Qwen3-32B takes 6.26\,s on one physical GPU,
4.24\,s on two and 3.86\,s on four.

\subsection{Simulator fidelity}
\label{sec:eval:fidelity}

\mypar{Accuracy} \sys matches ns-3 within 0.1\% on average on every cell,
over every packet's round-trip time and every flow's completion time. The mean round-trip error is at most 0.085\% and
the mean completion-time error at most 0.0135\%. The 2,048-GPU MoE layer,
the one cell where congestion control acts on a large share of the
packets, reads 0.003\% and 0.001\%.

\mypar{Congestion control and flow control} The two simulators make the same
control decisions. On a 2,048-GPU all-to-all of 16\,MiB per GPU
on a fat tree, the cell with the most congestion we simulate, the
switches of \sys and ns-3 flag 7,984,189 and 7,986,342 packets as
congested, the signal that slows a flow down, and the collective completes
at 615,876 and 617,128\,ns, with pause frames and every other count within
0.3\%.

\mypar{Packet-level versus analytical} The accuracy requires packet-level
simulation. SimAI's analytical mode computes each collective's time from
its size and the bus bandwidth alone. It underestimates the completion time
of a 2,048-GPU all-to-all by 43\% and of a 2,048-GPU MoE layer
by 8\% against the ns-3 it builds on.

\subsection{Performance breakdown}
\label{sec:eval:layer}

\begin{table}[t]
\begin{center}
\begin{small}
\setlength{\tabcolsep}{3pt}
\begin{tabular}{lrrrr}
\toprule
Mechanism removed & \shortstack{Dense\\layer} & \shortstack{MoE\\layer} & \shortstack{All-\\to-all} & Ring \\
\midrule
A warp for every NIC every round & 1.45$\times$ & 1.25$\times$ & 2.72$\times$ & 1.27$\times$ \\
A walk over every flow of a NIC & 2.45$\times$ & 1.00$\times$ & 1.31$\times$ & 20.0$\times$ \\
Rounds of the least link delay & 1.40$\times$ & 1.24$\times$ & 1.00$\times$ & 1.02$\times$ \\
State kept per packet & \multicolumn{4}{c}{409\,GB against 73\,GB} \\
\bottomrule
\end{tabular}
\end{small}
\end{center}
\caption{Ablation on 2,048 simulated GPUs, each row replacing one part
of a mechanism, with the entry the device time relative to the full
design; the last row is the memory of the whole MoE training step.}
\label{tab:ablation}
\end{table}

\mypar{Ablation} The ablation in Table~\ref{tab:ablation} removes each mechanism and shows
which part of the gain it carries. A warp for every NIC in every round costs most on the all-to-all, 2.72$\times$, whose
NICs are all busy for only part of each round. A walk over every flow of a
NIC's groups costs most on the ring all-reduce, 20$\times$, where one flow
in hundreds is active, and nothing on the MoE layer, where a quarter are.
Rounds of the least link delay cost 1.24$\times$ to 1.40$\times$ on the layers.
State kept per packet, computed from the packet counts of
\S\ref{sec:motivation:challenges}, would take 409\,GB for the MoE
training step against 73\,GB, more than one physical GPU holds.

\mypar{Time breakdown} The time of a round falls in the Serve phase and
little in the synchronisations. On the 2,048-GPU training
layers, the Serve phase takes 72\% to 88\% of the device time
and the four synchronisations of a round together at most 3.2\%.

\subsection{Design space exploration opportunities}
\label{sec:eval:case}

\sys can answer the
questions asked before a cluster is changed. We ask two, on parallelism
configuration and expert imbalance. For expert imbalance we set \sys's
measurement beside the slowdown that an estimate from link bandwidth alone
predicts.

\mypar{Parallelism configuration} We ask which combination of tensor and
expert parallelism gives GPT-OSS 120B the shortest 2,048-GPU
training step and simulate the whole training step of eight configurations.
\sys simulates all eight in 6.0 hours in
total, where SimAI takes 21.3 hours for one. The simulated training step times span
1.61$\times$, from 3.56\,s at tensor parallelism 1 with expert parallelism
64 to 5.75\,s, and on the two configurations SimAI completed, its training
step times agree with \sys's within 0.4\%.

\begin{figure}[t]
\centering
\begin{tikzpicture}
\begin{axis}[
    scale only axis, width=0.76\columnwidth, height=1.45cm,
    xmode=log, log basis x=2, xmin=1.7, xmax=9.4, xtick={2,4,8}, xticklabels={2,4,8},
    ymin=0, ymax=8.5, ytick={1,4,8},
    tick label style={font=\scriptsize}, label style={font=\small},
    xlabel={Hot-rank load ($\times$ mean)}, ylabel={Decode slowdown ($\times$)},
    legend style={font=\scriptsize, draw=none, at={(0.5,1.02)}, anchor=south, legend columns=3, /tikz/every even column/.append style={column sep=4pt}},
    legend cell align=left, grid=major, grid style={black!10},
]
\addplot+[mark=*, thick, blue] coordinates {(2,1.120) (4,1.637) (8,3.147)};
\addlegendentry{1 hot rank}
\addplot+[mark=square*, thick, red] coordinates {(2,1.017) (4,1.578) (8,3.148)};
\addlegendentry{4 hot ranks}
\addplot+[mark=none, dashed, black!60] coordinates {(2,2) (4,4) (8,8)};
\addlegendentry{bandwidth estimate}
\end{axis}
\end{tikzpicture}
\caption{256-GPU decode step of Qwen3-235B-A22B when
the hot ranks of every expert-parallel group receive a multiple of the mean
bytes, against an estimate from link bandwidth.}
\label{fig:imbalance}
\end{figure}
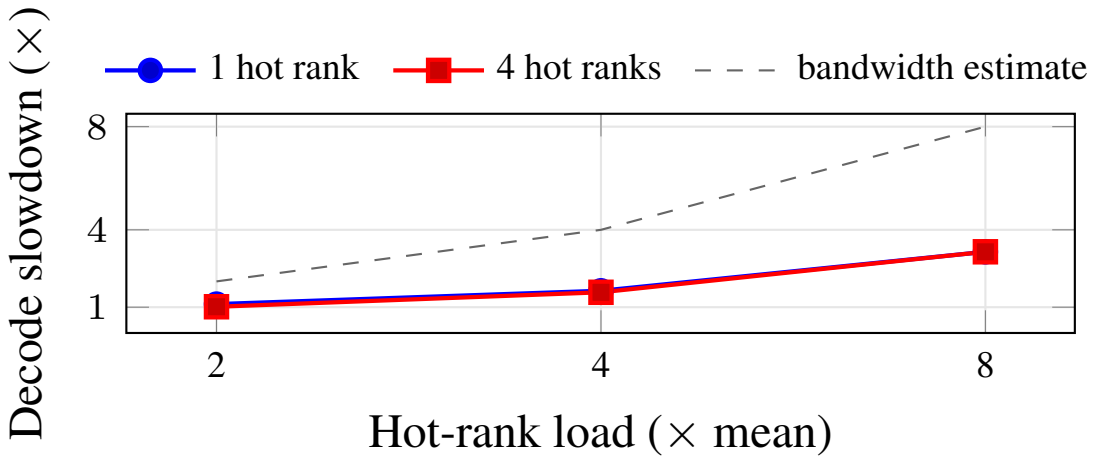

\mypar{Expert imbalance} A hot expert lengthens the decode step by much less
than the traffic it draws. On the 256-GPU decode step of
Qwen3-235B-A22B, we route each layer's dispatch and combine so that $h$
ranks of every expert-parallel group receive $k$ times the mean bytes while
the total stays the same. A count of link bandwidth predicts a decode step $k$
times longer. \sys measures 1.64$\times$ at $k$ of 4 and 3.15$\times$
at 8, and the number of hot ranks matters little beyond $k$ of 2
(Figure~\ref{fig:imbalance}). A serving system that tolerates a fourfold
imbalance therefore pays 1.6$\times$ on the time between tokens, not
4$\times$.

\section{Related work}
\label{sec:related}

\mypar{AI simulators} AI simulators model the network with analytical or
flow-level models~\citep{astrasim2,qin2026phantora,yang2026charon} or drive
packet-level simulators on CPUs~\citep{wang25simai,shen2025atlahs}. \sys
takes the same execution traces as the packet-level ones and simulates them
faster, while preserving packet-level fidelity and lossless transport.

\mypar{Parallel packet-level simulation on CPUs} Parallel simulators on CPUs
synchronise their parts conservatively~\citep{chandy79,fujimoto90,nicol93yawns}
and partition the network or reorganise its state across
threads~\citep{bai24unison,dons}. \sys preserves the same causality on a
GPU and draws its parallelism from the structure of collective
communication.

\mypar{GPU-based network simulation} GeDES~\citep{gedes}, NSX~\citep{nsx}
and Multiverse~\citep{gui25multiverse} are the packet-level simulators on
GPUs closest to \sys (\S\ref{sec:motivation:scale}). \sys simulates DCQCN
over PFC, which GeDES replaces with TCP and NSX and Multiverse do not state
in full, and it draws its parallelism from one simulation, not from a batch
of them. It differs from GeDES and Multiverse in preserving causality.

\mypar{Approximate simulation} Approximate simulators decompose the
network~\citep{parsimon}, learn its behaviour~\citep{m3,mimicnet,deepqueuenet},
or skip the periods of an LLM training step that repeat or reach a steady
state~\citep{long2026wormhole,wang2026hygra}. \sys simulates every packet
instead of approximating the network, and it composes with skipping of repeated periods.

\section{Conclusion}
\label{sec:conclusion}

We present \sys{}, a GPU-based packet-level simulator for large-scale AI
clusters. \sys{} exploits the communication structure of LLM workloads,
which is known before the simulation, to simulate thousands of GPUs on one
physical GPU while preserving causality and lossless transport. It enables practical
packet-level what-if analysis of large-scale deployments.

\bibliography{references}
\bibliographystyle{mlsys2025}

\end{document}